\documentclass[11pt,fleqn]{article}
\usepackage{graphicx} 
\usepackage{amsmath}
\usepackage{authblk}

\usepackage[top=30mm, bottom=30mm, left=25mm, right=25mm]{geometry}

\numberwithin{equation}{section}

\usepackage{hyperref}
\hypersetup{
        unicode,	
        colorlinks,
        citecolor=magenta,
        linkcolor=magenta, 
        urlcolor=magenta,
        bookmarksopen=true,
        bookmarksopenlevel=\maxdimen,
      }

\def\a{\alpha}
\def\s{\sigma}
\def\p{\partial}
\def\pb{\overline\partial}
\def\d{\delta}
\def\l{\lambda}

\def\b{\beta}
\def\lh{\widehat\lambda}
\def\St{\widetilde\Sigma}
\def\oh{\widehat\omega}
\def\g{\gamma}

\def\S{\Sigma}
\def\r{\rho}
\def\N{\nabla}
\def\Nb{\overline\nabla}
\def\O{\Omega}
\def\Oh{\widehat\Omega}
\def\o{\omega}
\def\ab{\overline\alpha}
\def\bb{\overline\beta}
\def\gb{\overline\gamma}
\def\b{\beta}
\def\g{\gamma}

\def\rb{\overline\rho}
\def\Rh{\widehat R}
\def\Ah{\widehat A}
\def\Sh{\widehat\Sigma}
\def\Th{\widehat T}
\def\Nh{\widehat\nabla}
\def\L{\Lambda}
\def\Gat{\widetilde\Gamma}
\def\Pib{\overline\Pi}
\def\Ch{\widehat C}

\title{\bf\huge The non-minimal pure spinor string in Ramond-Ramond backgrounds}
\author{Osvaldo Chandia\footnote{\href{mailto:ochandiaq@gmail.com}{ochandiaq@gmail.com}}
 }
\affil{\em{Departamento de Ciencias, Facultad de Artes Liberales, Universidad Adolfo Ib\'a\~nez, Chile}}

\date{december 2026}

\begin{document}

\maketitle

\begin{center}
    {\bf Abstract}
\end{center}
We construct the classical composite $b$ ghosts of the non-minimal
type II pure-spinor superstring in on-shell curved backgrounds with
Ramond--Ramond flux. The mixed BRST transformations of the
non-minimal fields induce an additional term in each chiral
$b$ ghost. We show that the descent in left and right ghost number
terminates after this first correction, yielding representatives
that satisfy $Qb_L=T_L$ and $Qb_R=T_R$ for the total BRST charge.

\setcounter{page}0
\thispagestyle{empty}
\newpage

\tableofcontents

\parskip = 0.1in

\section{Introduction}\label{sec1}
The pure-spinor formalism describes the superstring in a
manifestly supersymmetric way. Its reparametrization antighost is
a composite of the world-sheet fields. It provides a BRST primitive
for the stress tensor and is needed to construct the insertions
associated with world-sheet moduli in multiloop amplitudes. For the
type II string there are two such composites, $b_L$ and $b_R$. They
must satisfy
\[
 Qb_L=T_L,\qquad Qb_R=T_R,\qquad Q=Q_L+Q_R,
\]
where $Q$ acts by the graded BRST bracket and $T_L,T_R$ are the
stress tensors of the full non-minimal theory.

In flat space, the non-minimal pure-spinor variables allow one to
construct the composite antighost covariantly. In a curved
heterotic background, the construction can be expressed in terms
of an RNS-like vector built from the minimal and non-minimal fields.
For type II backgrounds whose Ramond--Ramond (RR) bispinor
$P^{\alpha\bar\beta}$ satisfies additional conditions, including
$AdS_5\times S^5$, there is also a construction using the minimal
variables alone \cite{Berkovits:2005bt,Berkovits:2014ama,Berkovits:2010zz}.

In curved type II superspace, $Q_L$ and $Q_R$ both act on the
background superfields and induce mixed transformations of the
non-minimal fields. For example, the left-moving composite
obtained from the $Q_L$ calculation leaves a residual term under
the full BRST charge. The variation of the non-minimal part of the
stress tensor must be included when identifying this term. The
mixed transformations follow from the curved-background
non-minimal BRST algebra \cite{Chandia:2014sta,Chandia:2013ima}.

We construct the classical antighosts by organizing the BRST
equations according to left and right ghost number. In the left
sector, the first equation fixes an RR-dependent correction
$b_L^1$ to the leading composite $b_L^0$. Its $Q_R$ variation
reduces to a contraction that vanishes by the right pure-spinor
constraint. The exchanged calculation gives the right-moving
antighost, so both descents terminate with $b_I=b_I^0+b_I^1$ for
$I=L,R$. The formulas are local on the patches
$(\lambda_I\widehat{\lambda}_I)\ne0$ and involve no inverse of
the RR bispinor. They apply to on-shell type IIA and type IIB
backgrounds, including backgrounds where $P$ is degenerate.

This paper is organized as follow. Section \ref{sec2} reviews the pure spinro string in a flat background. Section \ref{sec3} reviews the non-minimal pure spinor string for the heterotic string in a curved backgorund. Section \ref{sec4} defines the type II superstring in the non-minimal pure spinor formalism. We find the BRST tranformations of the non-minimal pure spinor variables. Section \ref{sec5} is dedicated to the construction of the $b$-ghosts.

\section{Review of the superstring in flat space}\label{sec2}
Consider a superstring in a flat superspace in the pure spinor formalism \cite{Berkovits:2000fe}. The world-sheet action is a free action for the ten-dimensional superspace variables $(X^m,\theta^\a,p_\a)$ with $m=0, \dots, 9;\a=1, \dots, 16$, the pure spinor variables $(\l^\a,\o_\a)$ with the pure spinor constraint $\l\g^m\l=0$ and $\o_\a$ is defined up to the gauge invariance $\d\o_\a=(\l\g_m)_\a\L^m$, where $\L^m$ is the parameter transformation. Physical states are defined in the cohomology of the nilpotent BRST charge
\begin{align}\label{brst0}
    Q=\oint d\s\l^\a d_\a ,
\end{align}
where $d_\a$ is the generator of superspace translations, and it is given by
\begin{align}
    d_\a=p_\a-\frac12(\g_m\theta)_\a\p X^m-\frac18(\g_m\theta)_\a(\theta\g^m\p\theta).
\end{align}
The stress-energy tensor $T=-\frac12\p X_m\p X^m-p_\a\p\theta^\a-\o_\a\p\l^\a$ is BRST invariant and it was noted in \cite{Berkovits:2005bt} that there exists a composite $b$-ghost that satisfies $Qb=T$. To achieve this goal in a covariant manner, Berkovits introduced a set of new pure spinor variables that do not spoil the spcetrum of the theory. These new variables are called non-minimal pure spinor variables and consist in the even conjugate pair $(\oh^\a,\lh_\a)$ and the odd conjugate pair $(s^\a,r_\a)$. They are constrained by $\lh\g^m\lh=\lh\g^m r=0$ and $s^\a$ and $\oh^\a$ are defined up to $\d s^\a=(\lh\g_m)^\a\O^m, \d\oh^\a=-(r\g_m)^\a\O^m+(\lh\g_m)^\a{\widetilde\O}^m$, where $\O^m, {\widetilde\O}^m$ are the parameters of these gauge transformation. The new variables add $\oint \oh^\a r_\a$ to the BRST charge \eqref{brst0} and the BRST transformations of the non-minimal variables are\footnote{The BRST charge is now given by $Q=\oint\left(\l^\a d_\a+\oh^\a r_\a\right)$.}
\begin{align}\label{qnm}
    Q\lh_\a=-r_\a,\quad Qs^\a=\oh^\a,\quad Qr_\a=Q\oh^\a=0.
\end{align}
It turns out that the $b$-ghost is given by \cite{Berkovits:2013pla} (see also \cite{Berkovits:2014ama})
\begin{align}\label{bh0}
    b=-s^\a\p\lh_\a-\o_\a\p\theta^\a+\frac1{2(\l\lh)}(\o\g_m\lh)(\l\g^m\p\theta)+\Pi_m\Gat^m-\frac1{4(\l\lh)}(\l\g^{mn}r)\Gat_m\Gat_n,
\end{align}
where $(\l\lh)=\l^\a\lh_\a$ and
\begin{align}\label{Gtis}
    \Gat^m=\frac1{2(\l\lh)}(d\g^m\lh)+\frac1{8(\l\lh)^2}(r\g^{mnp}\lh)N_{np},
\end{align}
where $N_{np}=\frac12(\l\g_{np}\o)$. Note that this expression is invariant under $\d\o_\a=(\l\g_m)_\a\L^m$.

Using the BRST tranformations we obtain
\begin{align}\label{QGt}
    Q\Gat^m=-\frac1{2(\l\lh)}\Pi^n(\lh\g^m\g_n\l)-\frac1{4(\l\lh)^2}(\l\g_{np}r)(\lh\g^p\g^m\l)\Gat^n,
\end{align}
and the $b$-ghost of \eqref{bh0} satisfies $Qb=T$, where $T$ is the stress-energy tensor for the minimal variables and for the non-minimal variables, that is $T=-\frac12\p X_m\p X^m-p_\a\p\theta^\a-\o_\a\p\l^\a-\oh^\a\p\lh_\a-s^\a\p r_\a$. Besides \eqref{qnm}, we need
\begin{align}
    Qd_\a=-(\l\g_m)_\a\Pi^m,\quad Q\o_\a=d_\a,\quad Q\p\theta^\a=\p\l^\a,\quad Q\Pi^m=(\l\g^m\p\theta),
\end{align}
to prove \eqref{QGt} and $Qb=T$ \cite{Berkovits:2014ama}. 

In the next section we review the construction of the $b$-ghost for the heterotic superstring in a curved background.

\section{BRST transformations of the non-minimal pure spinor variables in the heterotic superstring curved background}\label{sec3}
In this section we review the construction of the $b$-ghost in the curved heterotic superstring background \cite{Chandia:2013ima,Berkovits:2014ama}. The minimal pure spinor system is based on the curved ten-dimensional superspace coordinates $Z^M$, where the range of $M$ is $(0, \dots, 9;1, \dots, 16)$, and the minimal pure spinor ghosts. The BRST transformations of these variables are \cite{Chandia:2006ix}
\begin{align}\label{qmcurved}
    &Qd_\a=-(\l\g_a)_\a \Pi^a+\l^\b\l^\g\o_\r R_{\a\b\g}{}^\r+\S_\a{}^\b d_\b,\quad Q\o_\a=d_\a+\S_\a{}^\b\o_\b,\quad Q\l^\a=-\l^\b\S_\b{}^\a,\cr 
    &Q\Pi^\a=\N\l^\a+\Pi^\b\S_\b{}^\a,\quad Q\Pi^a=(\l\g^a\Pi)+\l^\a\Pi^bT_{\a b}{}^a-\Pi^b\S_b{}^a,
\end{align}
where $\Pi^A=\p Z^M E_M{}^A(Z)$ with $E_M{}^A(Z)$ being the supervielbein, $R_{\a\b\g}{}^\r$ is a component of the curvature 2-form $R_\a{}^\b=d\O_\a{}^\b+\O_\a{}^\g\O_\g{}^\b$ with $\O_\a{}^\b$ being the connection one-form. The covariant derivative of the pure spinor ghost is defined as
\begin{align}
    \N\l^\a=\p\l^\a+\l^\b\p Z^M\O_{M\b}{}^\a,
\end{align}
and the $\S$'s are field-dependent Lorentz rotation parameters and are given by
\begin{align}
    &\S_\a{}^\b=\d_\a^\b\S+\frac14(\g^{ab})_\a{}^\b\S_{ab} \cr 
    &=\l^\g\O_{\g\a}{}^\b=\d_\a^\b(\l^\g\O_\g)+\frac14(\g^{ab})_\a{}^\b(\l^\g\O_{\g ab}).
\end{align}
Note that $\S$ satisfies the equation \cite{Chandia:2014sta}
\begin{align}\label{QSis}
    Q\S_\a{}^\b-\S_\a{}^\g\S_\g{}^\b=\frac12\l^\g\l^\r R_{\g\r\a}{}^\b.
\end{align}

We add now the non-minimal pure spinor variables. They are the pair of conjugate even world-sheet fields $(\widehat\omega^\a,\widehat\l_\a)$ and the pair of odd world-sheet field $(s^\a,r_\a)$ subject to the constraints
\begin{align}\label{NMc}
    (\lh\gamma^m\lh)=(\lh\gamma^m r)=0.
\end{align}
The BRST transformations of these non-minimal variables derived in \cite{Chandia:2013ima} are of the form
\begin{align}\label{NM1}
    &Q\oh^{\a}=-\oh^\b\St_\b{}^\a,\quad Q\lh_\a=-r_\a+\St_\a{}^\b\lh_\b,\cr 
    &Qr_\a=\St_\a{}^\b r_\b,\quad Qs^\a=\oh^\a+s^\b\St_\b{}^\a,
\end{align}
where $\St$ is constrained by $Q^2=0$ on the non-minimal variables. It has to satisfy
\begin{align}\label{QStis}
    Q\St_\a{}^\b-\St_\a{}^\g\St_\g{}^\b=0.
\end{align}
Since the minimal variables change with a rotation parametrized by $\S$ we expect
\begin{align}
    \St_\a{}^\b=\S_\a{}^\b+X_\a{}^\b,
\end{align}
and combining equations \eqref{QSis} and \eqref{QStis} implies that $X$ has the form
\begin{align}\label{theX}
    X_\a{}^\b=x\d_\a^\b(\l\O)-\frac14(\g^{ab})_\a{}^\b \l^\g T_{\g ab},
\end{align}  
where $x$ is a constant to be fixed below. 

We now construct the $b$-ghost as in \cite{Berkovits:2014ama}. We first define 
\begin{align}
    D_\a=d_\a-X_\a{}^\b\o_\b.
\end{align}
This new variable is invariant under $\d\o_\a=(\g_a\l)_\a\L^a$ when the $x$ in \eqref{theX} is $+3$. And the BRST transformation of $D_\a$ is
\begin{align}
    QD_\a=-(\l\g_a)_\a\Pi^a+\St_\a{}^\b D_\b.
\end{align}
Similarly, the BRST transformation of $\o_\a$ can be expressed as
\begin{align}
    Q\o_\a=D_\a+\St_\a{}^\b\o_\b. 
\end{align}
And we also have
\begin{align}
    Q\l^\a=\l^\b X_\b{}^\a-\l^\b\St_\b{}^\a=8\l^\a(\l\O)-\l^\b\St_\b{}^\a.
\end{align}
Since the set of variables $(D_\a,\o_\a,\l^\a,\lh_\a,r_\a)$ changes under $Q$ as in a flat spacetime up to a rotation parameterized by $\St$ with the exception of $\l^\a$ whose BRST variation has one more term shown above, we define a $\Gat^a$ as in a flat spacetime
\begin{align}
    \Gat^a=\frac1{2(\l\lh)}(D\g^a\lh)+\frac1{8(\l\lh)^2}(r\g^{abc}\lh)N_{bc},
\end{align}
which transforms as
\begin{align}\label{QGtC}
    Q\Gat^a=-\frac1{2(\l\lh)}\Pi^b(\lh\g^a\g_b\l)-\frac1{4(\l\lh)^2}(\l\g_{bc}r)(\lh\g^c\g^a\l)\Gat^b+\Gat^b\St_b{}^a.
\end{align}
The proof of this relation is direct. The BRST transformations in curved space have the form $Q_{\mbox{flat}}+Q_{\mbox{rot}}+{\widetilde Q}$, where $Q_{\mbox{flat}}$ is as in flat space and reproduce the first two terms in the rhs of \eqref{QGtC}, $Q_{\mbox{rot}}$ are the part of the BRST transformations that depend on $\St$ and ${\widetilde Q}$ is only present in the transformation of $\l^\a$. Applying ${\widetilde Q}$ we obtain
\begin{align}
    {\widetilde Q}\Gat^a=-8(\l\O)\Gat^a.
\end{align}
Similarly, applying $Q_{\mbox{rot}}$ we obtain
\begin{align}
    Q_{\mbox{rot}}\Gat^a=8(\l\O)\Gat^a+\Gat^b\St_b{}^a.
\end{align}
Then, adding all the contributions, we arrive in \eqref{QGtC}.

Following the construction of the flat spacetime case, the $b$-ghost takes the form
\begin{align}\label{bhc}
    b=-s^\a\N\lh_\a-\o_\a\Pi^\a+\frac1{2(\l\lh)}(\o\g_a\lh)(\l\g^a\Pi)+\Pi_a\Gat^a-\frac1{4(\l\lh)}(\l\g^{ab}r)\Gat_a\Gat_b.
\end{align}
Noting that
\begin{align}
    &Q\Pi^\a=\N\l^\a-\Pi^\b X_\b{}^\a+\Pi^\b\St_\b{}^\a,\cr
    &Q\Pi^a=(\l\g^a\Pi)-\Pi^b\St_b{}^a,
\end{align}
we obtain
\begin{align}
    Qb=Q(-s^\a\N\lh_\a)-\frac12\Pi_a\Pi^a-d_\a\Pi^\a-\o_\a\N\l^\a,
\end{align}
which is the stress-energy tensor.

The BRST transformations of \eqref{NM1} are difficult to generalize to the type II superstring case and it prevented the construction of the type II $b$-ghosts \cite{Chandia:2019klv}. Note that the transformations of \eqref{NM1} were
found in \cite{Chandia:2013ima} by demanding nilpotency of the minimal BRST charge. There is a different approach in which the full BRST charge is nilpotent when it acts on the non-minimal variables \cite{Chandia:2014sta}. We review this alternative construction and then show that they are related to \eqref{NM1} after a field redefinition.

It was found in \cite{Chandia:2014sta} that the BRST transformations for the non-minimal variables are given by
\begin{align}\label{NM2}
    &Q\oh^{\a}=s^\b A_\b{}^\a-\oh^\b\Sigma_\b{}^\a,\quad Q\lh_\a=-r_\a+\Sigma_\a{}^\b\lh_\b,\cr 
    &Qr_\a=A_\a{}^\b \lh_\b+\Sigma_\a{}^\b r_\b,\quad Qs^\a=\oh^\a+s^\b\Sigma_\b{}^\a,
\end{align}
where $A_\a{}^\b$ was implied by nilpotency of the transformations in \eqref{NM2} and it is equal to
\begin{align}
    A_\a{}^\b=\frac12\l^\gamma\l^\rho R_{\gamma\rho\a}{}^\b. 
\end{align}
We now relate the transformations \eqref{NM1} and \eqref{NM2}. We start with \eqref{NM2} and redefine
\begin{align}\label{redef}
    &\lh'_\a=\lh_\a,\qquad \oh'^\a=\oh^\a-s^\b Y_\b{}^\a,\cr 
    &s'^\a=s^\a,\qquad r'_\a=r_\a+Y_\a{}^\b\lh_\b{},
\end{align}
where $Y_\a{}^\b$ will be chosen such that the prime variables transform as \eqref{NM1}. We obtain
\begin{align}\label{QpNM}
    &Q\oh'^\a=s'^\b A'_\b{}^\a-\oh'^\b(Y_\b{}^\a+\Sigma_\b{}^\a),\quad Q\lh'_\a=-r'_\a+(Y_\a{}^\b+\Sigma_\a{}^\b)\lh_\b,\cr 
    &Qr'_\a=A'_\a{}^\b\lh'_\b+(Y_\a{}^\b+\Sigma_\a{}^\b)r'_\b,\quad Qs'^\a=\oh'^\a+s'^\b(Y_\b{}^\a+\Sigma_\b{}^\a),
\end{align}
where 
\begin{align}\label{Apis}
    A'_\a{}^\b=A_\a{}^\b+QY_\a{}^\b-\S_\a{}^\g Y_\g{}^\b-Y_\a{}^\g\S_\g{}^\b-Y_\a{}^\g Y_\g{}^\b.
\end{align}
The transformations of \eqref{QpNM} are the transformations of \eqref{NM1} for $A'_\a{}^\b=0$. The solution to this equation is
\begin{align}\label{Xab}
    Y_\a{}^\b=y(\l^\g\O_\g)\d_\a^\b-\frac14(\g^{ab})_\a{}^\b \l^\g T_{\g ab},
\end{align}
where $y$ is an arbitrary constant that was not included in \cite{Berkovits:2014ama}. 
In fact, with this value of $Y_\a{}^\b$ we obtain
\begin{align}
    A'_\a{}^\b=\frac12\l^\g\l^\r R_{\g\r\a}{}^\b+\frac12 y\l^\g\l^\r \N_{(\a}\O_{\r)}\d_\a^\b-\frac18\l^\g\l^\r (\g^{ab})_\a{}^\b\left(\N_{(\g}T_{\r)ab}+T_{(\g a}{}^c T_{\r)cb}\right).
\end{align}
Recall that $R_{\g\r\a}{}^\b=\N_{(\g}\O_{\r)}\d_\a^\b+\frac14(\g^{ab})_\a{}^\b R_{\g\r ab}$ and that $\l^\g\l^\r\N_{(\g}\O_{\r)}=0$ and we get
\begin{align}
    A'_\a{}^\b=\frac18\l^\g\l^\r (\g^{ab})_\a{}^\b\left(R_{\g\r ab}-\N_{(\g}T_{\r)ab}-T_{(\g a}{}^c T_{\r)cb}\right),
\end{align}
which vanishes because of the Bianchi identity involving $R_{[\g\r a]b}$ and the pure spinor condition. Note that \eqref{Xab} coincides with the definition \eqref{theX} with the choice $y=3$ which is helpful to construct the $b$-ghost of the pure spinor formalism.

In the next section we will generalize the BRST transformations of \eqref{NM2} for the type II superstring, then we will find BRST transformations in the form of \eqref{NM1} and finally construct the corresponding $b$-ghosts fields. We first review the minimal type II superstring in curved background.

\section{The type II superstring in a curved background}\label{sec4}

Consider the type II superstring in a curved background. The action is
\begin{align}\label{Smin}
    &S_{\mbox{min}}=\int \frac12\Pi_a\Pib^a+\frac12\Pi^A\Pib^B B_{BA}+d_{L\a}\Pib^{\a
    }+d_{R\ab}\Pi^{\ab}+\o_{L\a}\Nb\l_L^\a+\o_{R\ab}\N\l_R^{\ab}\cr 
    &+d_{L\a}d_{R\bb}P^{\a\bb}+\l_L^\a\o_{L\b}d_{R\gb}C_\a{}^{\b\gb}+d_{L\g}\l_R^{\ab}\o_{R\bb}\Ch_{\ab}{}^{\bb\g}+\l_L^\a\o_{L\b}\l_R^{\gb}\o_{R\rb} S_{\ab\gb}{}^{\b\rb},
\end{align}
where the background super-coordinates are $Z^M, M=(0,\dots,9;1,\dots,32)$ and $\Pi^A=\p Z^M E_M{}^A(Z), \Pib^A=\pb Z^M E_M{}^A(Z)$, where $E_M{}^A$ is the super-vielbein. The covariant derivatives are defined as
\begin{align}
    \Nb\l_L^\a=\pb\l_L^\a+\l_L^\b\pb Z^M\O_{M\b}{}^\a,\quad \N\l_R^{\ab}=\p\l_R^{\ab}+\l_R^{\bb}\p Z^M\Oh_{M\bb}{}^{\ab},
\end{align}
and the super-connections have the properties \cite{Berkovits:2001ue}
\begin{align}
    \O_{M\b}{}^\a=\d_\b^\a\O_M+\frac14(\g^{ab})_\b{}^\a\O_{Mab},\quad \Oh_{M\bb}{}^{\ab}=\d_{\bb}^{\ab}\Oh_M+\frac14(\g^{ab})_{\bb}{}^{\ab}\Oh_{Mab}.
\end{align}
The action \eqref{Smin} is invariant under BRST transformations generated by
\begin{align}\label{QLRmin}
    &Q_L^{\mbox{min}}=\oint\l_L^\a d_{L\a},\cr 
    &Q_R^{{\mbox{min}}}=\oint\l_R^{\ab} d_{R\ab}.
\end{align}
$(Q_L^{{\mbox{min}}})^2=(Q_R^{{\mbox{min}}})^2=\{Q_L^{{\mbox{min}}},Q_R^{{\mbox{min}}}\}=0$ and $\pb(\l_L^\a d_{L\a})=\p(\l_R^{\ab}d_{R\ab})=0$ put the background on-shell. That is, the torsion, the curvature components, together with the other background fields in the action, are constrained. We use the constraints used in \cite{Chandia:2019klv}. 

The pure spinor BRST transformations of the minimal variables were found in \cite{Chandia:2014sta}, here we quote the result and assume that they are unaffected by the non-minimal sector so we don't distinguish $Q$ and $Q^{\mbox{min}}$ in this case. For example, the variable $d_{L\a}$ transforms as
\begin{align} 
    &Q_Ld_{L\a}=-(\l_L\g_a)_\a\Pi^a+\l_L^\b R_{\b\a\g}{}^\r\l_L^\g\o_{L\r}+(\S_L)_\a{}^\b d_{L\b},\cr 
    &Q_Rd_{L\a}=\l_R^{\bb} R_{\bb\a\g}{}^{\r}\l_L^\g\o_{L\r}+(\S_R)_\a{}^\b d_{L\b},
\end{align}
where the rotation parts are defined as
\begin{align}
    (\S_L)_\a{}^\b=\l_L^\g\O_{\g\a}{}^\b ,\quad (\S_R)_\a{}^\b=\l_R^{\gb}\O_{\gb\a}{}^\b .
\end{align}
Similarly, for $d_{R\ab}$ we have
\begin{align} 
    &Q_Ld_{R\ab}=\l_L^{\b} \Rh_{\b\ab\gb}{}^{\rb}\l_R^{\gb}\o_{R\rb}+(\Sh_L)_{\ab}{}^{\bb} d_{R\bb},\cr 
    &Q_Rd_{R\ab}=(\l_R\g_a)_{\ab}\Pib^a+\l_R^{\bb} \Rh_{\bb\ab\gb}{}^{\rb}\l_R^{\gb}\o_{R\rb}+(\Sh_R)_{\ab}{}^{\bb} d_{R\b},
\end{align}
where the rotation parts are defined as
\begin{align}
    (\Sh_L)_{\ab}{}^{\bb}=\l_L^\g\Oh_{\g\ab}{}^{\bb} ,\quad (\Sh_R)_{\ab}{}^{\bb}=\l_R^{\gb}\Oh_{\gb\ab}{}^{\bb} .
\end{align}
The curvatures components in these formulas are defined from the two-forms 
\begin{align}
    R_\a{}^\b=d\O_\a{}^\b+\O_\a{}^\g\O_\g{}^\b,\quad \Rh_{\ab}{}^{\bb}=d\Oh_{\ab}{}^{\bb}+\Oh_{\ab}{}^{\gb}\Oh_{\gb}{}^{\bb}.
\end{align}

We now add the non-minimal sector. The non-minimal pure spinor variables are
\begin{align}
    (\lh_{L\a},\oh_L^\a;r_{L\a},s_L^\a),\quad (\lh_{R\ab},\oh_R^{\ab};r_{R\ab},s_R^{\ab}).
\end{align}
The BRST tranformations of the non-minimal variables in the left-sector  are \cite{Chandia:2014sta}
\begin{align}\label{QNM}
    &Q\oh_L^\a=s_L^\b A_\b{}^\a-\oh_L^\b\S_\b{}^\a,\quad Q\lh_{L\a}=-r_{L\a}+\S_\a{}^\b\lh_{L\b},\cr
    &Qr_{L\a}=A_\a{}^\b \lh_{L\b}+\S_\a{}^\b r_{L\b},\quad Qs_L^\a=\oh_L^\a+s_L^\b\S_\b{}^\a,
\end{align}
and the BRST transformations of the right sector non-minimal variables are
\begin{align}
    &Q\oh_R^{\ab}=s_R^{\bb} \Ah_{\bb}{}^{\ab}-\oh_R^{\bb}\Sh_{\bb}{}^{\ab},\quad Q\lh_{R\ab}=-r_{R\ab}+\Sh_{\ab}{}^{\bb}\lh_{R\bb},\cr 
    &Qr_{R\ab}=\Ah_{\ab}{}^{\bb}\lh_{R\bb}+\Sh_{\ab}{}^{\bb}r_{R\bb},\quad Qs_R^{\ab}=\oh_R^{\ab}+s_R^{\bb}\Sh_{\bb}{}^{\ab},
\end{align}
where
\begin{align}
    &\S_\a{}^\b=\l_L^\g\O_{\g\a}{}^\b+\l_R^{\gb}\O_{\gb\a}{}^\b\equiv(\S_L)_\a{}^\b+(\S_R)_{\a}{}^\b,\cr 
    &\Sh_{\ab}{}^{\bb}=\l_L^\g\Oh_{\g\ab}{}^{\bb}+\l_R^{\gb}\Oh_{\gb\ab}{}^{\bb}\equiv(\Sh_L)_{\ab}{}^{\bb}+(\Sh_R)_{\ab}{}^{\bb},
\end{align}
are field-dependent parameter of Lorentz rotations. The fields $A's$ are implied by nilpotency of $Q$ and are given by \cite{Chandia:2014sta}
\begin{align}
    &A_\a{}^\b=\frac12\l_L^\g\l_L^\r R_{\g\r\a}{}^\b+\l_L^\g\l_R^{\rb}R_{\g\rb\a}{}^\b\equiv (A_{LL})_{\a}{}^\b+(A_{LR})_\a{}^\b,\cr 
    &\Ah_{\ab}{}^{\bb}=\frac12\l_R^{\gb}\l_R^{\rb} \Rh_{\gb\rb\ab}{}^{\bb}+\l_L^\g\l_R^{\rb}\Rh_{\g\rb\ab}{}^{\bb}\equiv(\Ah_{RR})_{\ab}{}^{\bb}+(\Ah_{RL})_{\ab}{}^{\bb}.
\end{align}

The BRST charge can be expressed as $Q=Q_L+Q_R$ where we include the contribution from the non-minimal variables. As in the minimal sector, let us assume that both $Q_L$ and $Q_R$ are nilpotent and satisfy $\{Q_L,Q_R\}=0$. The BRST transformations of the non-minimal variables for the $L$-sector can be obtained using the $Q_L$-cohomology. Similarly, the BRST transformations of the non-minimal variables for the $R$-sector are obtained through the $Q_R$-cohomology. Comparing this result with \eqref{QNM} we then determine the transformations of the $L$-sector under $Q_R$ and the transformations of the $R$-sector under $Q_L$. Following \cite{Chandia:2014sta}, the transformations of the non-minimal variables of the $L$-sector under the action of $Q_L$ are
\begin{align}
    &Q_L\oh_L^\a=s_L^\b (A_{LL})_\b{}^\a-\oh_L^\b(\S_{L})_\b{}^\a,\quad Q_L\lh_{L\a}=-r_{L\a}+(\S_{L})_\a{}^\b\lh_{L\b},\cr
    &Q_Lr_{L\a}=(A_{LL})_\a{}^\b \lh_{L\b}+(\S_{L})_\a{}^\b r_{L\b},\quad Q_Ls_L^\a=\oh_L^\a+s_L^\b(\S_{L})_\b{}^\a.
\end{align}
Comparing with \eqref{QNM} we deduce
\begin{align}
    &Q_R\oh_L^\a=s_L^\b (A_{LR})_\b{}^\a-\oh_L^\b(\S_{R})_\b{}^\a,\quad Q_R\lh_{L\a}=(\S_{R})_\a{}^\b\lh_{L\b},\cr
    &Q_Rr_{L\a}=(A_{LR})_\a{}^\b \lh_{L\b}+(\S_{R})_\a{}^\b r_{L\b},\quad Q_Rs_L^\a=s_L^\b(\S_{R})_\b{}^\a.
\end{align}
Similarly, for the $R$-sector we have
\begin{align}
    &Q_R\oh_R^{\ab}=s_R^{\bb} (\Ah_{RR})_{\bb}{}^{\ab}-\oh_R^{\bb}(\Sh_{R})_{\bb}{}^{\ab},\quad Q_R\lh_{R\ab}=-r_{R\ab}+(\Sh_{R})_{\ab}{}^{\bb}\lh_{R\bb},\cr
    &Q_Rr_{R\ab}=(\Ah_{RR})_{\ab}{}^{\bb} \lh_{R\bb}+(\Sh_{R})_{\ab}{}^{\bb} r_{R\bb},\quad Q_Rs_R^{\ab}=\oh_R^{\ab}+s_R^{\bb}(\Sh_{R})_{\bb}{}^{\ab},
\end{align}
and
\begin{align}
    &Q_L\oh_R^{\ab}=s_R^{\bb} (\Ah_{RL})_{\bb}{}^{\ab}-\oh_R^{\bb}(\Sh_{L})_{\bb}{}^{\ab},\quad Q_L\lh_{R\ab}=(\Sh_{L})_{\ab}{}^{\bb}\lh_{R\bb},\cr
    &Q_Lr_{R\ab}=(\Ah_{RL})_{\ab}{}^{\bb} \lh_{R\bb}+(\Sh_{L})_{\ab}{}^{\bb} r_{R\bb},\quad Q_Ls_R^{\ab}=s_R^{\bb}(\Sh_{L})_{\bb}{}^{\ab}.
\end{align}
By construction, $Q_L^2, Q_R^2, \{Q_L,Q_R\}$ on the non-minimal variables vanish.

We now perform a change of variables of the form \eqref{redef} to obtain BRST transformations in the form of \eqref{NM1}. For the $L$-sector we define
\begin{align}
    &\lh'_{L\a}=\lh_{L\a},\qquad \oh'{_L^\a}=\oh_L^\a-s_L^\b(X_L)_\b{}^\a,\cr 
    &s'{_L^\a}=s_L^\a,\qquad r'_{L\a}=r_{L\a}+(X_L)_\a{}^\b\lh_{L\b},
\end{align}
which transform under $Q_L$ as
\begin{align}\label{qnmiiL}
    &Q_L\lh'_{L\a}=-r'_{L\a}+\left((X_L)_\a{}^\b+(\S_L)_\a{}^\b\right)\lh'_{L\b} ,\cr 
    &Q_L\oh'{_L^\a}=s'{_L^\b}(A'_{LL})_\b{}^\a-\oh'{_L^\b}\left((X_L)_\b{}^\a+(\S_L)_\b{}^\a\right),\cr 
    &Q_L s'{_L^\a}=\oh'{_L^\a}+s'{_L^\b}\left((X_L)_\b{}^\a+(\S_L)_\b{}^\a\right),\cr 
    &Q_Lr'_{L\a}=(A'_{LL})_\a{}^\b\lh'_{L\b}+\left((X_L)_\a{}^\b+(\S_L)_\a{}^\b\right)r'_{L\b},
\end{align}
where
\begin{align}
    (A'_{LL})_\a{}^\b=(A_{LL})_\a{}^\b+Q_L(X_L)_\a{}^\b-(X_L)_\a{}^\g(\S_L)_\g{}^\b-(\S_L)_\a{}^\g(X_L)_\g{}^\b-(X_L)_\a{}^\g(X_L)_\g{}^\b. 
\end{align}
The BRST transformations of \eqref{qnmiiL} take the form \eqref{NM1} if the equation
\begin{align}
    (A'_{LL})_\a{}^\b=0,
\end{align}
is satisfied. A solution to this equation is
\begin{align}\label{XL}
    (X_L)_\a{}^\b=x_L(\l_L^\g\O_\g)\d_\a^\b-\frac14(\g^{ab})_\a{}^\b \l_L^\g T_{\g ab},
\end{align}
for an unfixed constant $x_L$. Similarly we obtain
\begin{align}
    &Q_R\lh'_{L\a}=(\S_R)_\a{}^\b\lh'_{L\b},\cr 
    &Q_R\oh'{_L^\a}=s'{_L^\b}(A'_{LR})_\b{}^\a-\oh'{_L^\b}(\S_R)_\b{}^\a ,\cr
    &Q_Rs'{_L^\a}=s'{_L^\b}(\S_R)_\b{}^\a,\cr
    &Q_Rr'_{L\a}=(A'_{LR})_\a{}^\b\lh'_{L\b}+(\S_R)_\a{}^\b r'_{L\b},
\end{align}
where
\begin{align}
    (A'_{LR})_\a{}^\b=(A_{LR})_\a{}^\b+Q_R(X_L)_\a{}^\b-(X_L)_\a{}^\g(\S_R)_\g{}^\b-(\S_R)_\a{}^\g(X_L)_\g{}^\b. 
\end{align}
Using the form of $X_L$ we get
\begin{align}\label{A'LR}
    (A'_{LR})_\a{}^\b&=(1+x_L)\d_\a^\b\l_L^\g\l_R^{\rb}(\N_{\rb}\O_\g)+\frac14(\g^{ab})_\a{}^\b\l_L^\g\l_R^{\rb}(R_{\g\rb ab}-\N_{\rb}T_{\g ab})\cr 
    &=(1+x_L)\d_\a^\b\l_L^\g\l_R^{\rb}(\N_{\rb}\O_\g)-\frac14(\g^{ab})_\a{}^\b\l_L^\g\l_R^{\rb}(\g_{[a}P\g_{b]})_{\g\rb}.
\end{align}

Similarly, we now perform a change of variables of the form \eqref{redef} to obtain BRST transformations in the form of \eqref{NM1} for the $R$-sector, that is,
\begin{align}
    &\lh'_{R\ab}=\lh_{R\ab},\qquad \oh'{_R^{\ab}}=\oh_R^{\ab}-s_R^{\bb}(X_R)_{\bb}{}^{\ab},\cr 
    &s'{_R^{\ab}}=s_R^{{\ab}},\qquad r'_{R\ab}=r_{R\ab}+(X_R)_{\ab}{}^{\bb}\lh_{R\bb},
\end{align}
which transform under $Q_R$ as
\begin{align}\label{qnmiiR}
    &Q_R\lh'_{R\ab}=-r'_{R\ab}+\left((X_R)_{\ab}{}^{\bb}+(\Sh_R)_{\ab}{}^{\bb}\right)\lh'_{R\bb} ,\cr 
    &Q_R\oh'{_R^{\ab}}=s'{_R^{\bb}}(\Ah'_{RR})_{\bb}{}^{\ab}-\oh'{_R^{\bb}}\left((X_R)_{\bb}{}^{\ab}+(\Sh_R)_{\bb}{}^{\ab}\right),\cr 
    &Q_R s'{_R^{\ab}}=\oh'{_R^{\ab}}+s'{_R^{\bb}}\left((X_R)_{\bb}{}^{\ab}+(\Sh_R)_{\bb}{}^{\ab}\right),\cr 
    &Q_Rr'_{R\ab}=(\Ah'_{RR})_{\ab}{}^{\bb}\lh'_{R\bb}+\left((X_R)_{\ab}{}^{\bb}+(\Sh_R)_{\ab}{}^{\bb}\right)r'_{R\bb},
\end{align}
where
\begin{align}
    (\Ah'_{RR})_{\ab}{}^{\bb}=(\Ah_{RR})_{\ab}{}^{\bb}+Q_R(X_R)_{\ab}{}^{\bb}-(X_R)_{\ab}{}^{\gb}(\Sh_R)_{\gb}{}^{\bb}-(\Sh_R)_{\ab}{}^{\gb}(X_R)_{\gb}{}^{\bb}-(X_R)_{\ab}{}^{\gb}(X_R)_{\gb}{}^{\bb}. 
\end{align}
The BRST transformations of \eqref{qnmiiR} take the form \eqref{NM1} if the equation
\begin{align}
    (\Ah'_{RR})_{\ab}{}^{\bb}=0,
\end{align}
is satisfied. A solution to this equation is
\begin{align}\label{XR}
    (X_R)_{\ab}{}^{\bb}=x_R(\l_R^{\gb}\Oh_{\gb})\d_{\ab}^{\bb}-\frac14(\g^{ab})_{\ab}{}^{\bb} \l_R^{\gb} \Th_{\gb ab},
\end{align}
for an unfixed constant $x_R$. Similarly we obtain
\begin{align}
    &Q_L\lh'_{R\ab}=(\Sh_L)_{\ab}{}^{\bb}\lh'_{R\bb},\cr 
    &Q_L\oh'{_R^{\ab}}=s'{_R^{\bb}}(\Ah'_{RL})_{\bb}{}^{\ab}-\oh'{_R^{\bb}}(\Sh_L)_{\bb}{}^{\ab} ,\cr 
    &Q_Ls'{_R^{\ab}}=s'{_R^{\bb}}(\Sh_L)_{\bb}{}^{\ab},\cr
    &Q_Lr'_{R\ab}=(\Ah'_{RL})_{\ab}{}^{\bb}\lh'_{R\bb}+(\Sh_L)_{\ab}{}^{\bb} r'_{R\bb},
\end{align}
where
\begin{align}
    (\Ah'_{RL})_{\ab}{}^{\bb}=(\Ah_{RL})_{\ab}{}^{\bb}+Q_L(X_R)_{\ab}{}^{\bb}-(X_R)_{\ab}{}^{\gb}(\Sh_L)_{\gb}{}^{\bb}-(\Sh_L)_{\ab}{}^{\gb}(X_R)_{\gb}{}^{\bb}. 
\end{align}
Using the form of $X_R$ we get
\begin{align}
    (\Ah'_{RL})_{\ab}{}^{\bb}&=(1+x_R)\d_{\ab}^{\bb}\l_L^\g\l_R^{\rb}(\N_{\g}\Oh_{\rb})+\frac14(\g^{ab})_{\ab}{}^{\bb}\l_L^\g\l_R^{\rb}(\Rh_{\g\rb ab}-\Nh_{\g}\Th_{\rb ab})\cr 
    &=(1+x_R)\d_{\ab}^{\bb}\l_L^\g\l_R^{\rb}(\N_{\g}\Oh_{\rb})-\frac14(\g^{ab})_{\ab}{}^{\bb}\l_L^\g\l_R^{\rb}(\g_{[a}P\g_{b]})_{\g\rb}.
\end{align}
We construct the composite $b$-ghosts fields in the next section. 

\section{The $b$-ghost for the type II superstring}\label{sec5}
The pure spinor minimal action \eqref{Smin} is not only invariant under the BRST transformations generated by \eqref{QLRmin}, it is also invariant under conformal transformations generated by 
\begin{align}
    &T_L^{{\mbox{min}}}=-\frac12\Pi_a\Pi^a-d_{L\a}\Pi^\a-\o_{L\a}\N\l_L^\a,\cr 
    &T_R^{{\mbox{min}}}=-\frac12\Pib_a\Pib^a-d_{R\ab}\Pib^{\ab}-\o_{R\ab}\Nb\l_R^{\ab}.
\end{align}
Note that
\begin{align}\label{QsTs}
    Q_L^{{\mbox{min}}} T_L^{{\mbox{min}}}=Q_R^{{\mbox{min}}}T_R^{{\mbox{min}}}=Q_R^{{\mbox{min}}}T_L^{{\mbox{min}}}=Q_L^{{\mbox{min}}}T_R^{{\mbox{min}}}=0.
\end{align}
If we define $Q^{{\mbox{min}}}=Q_L^{{\mbox{min}}}+Q_R^{{\mbox{min}}}$ and $T^{{\mbox{min}}}=T_L^{{\mbox{min}}}+T_R^{{\mbox{min}}}$, nilpotency and \eqref{QsTs} can be summarized as
\begin{align}
    (Q^{\mbox{min}})^2=0,\qquad Q^{\mbox{min}}T^{\mbox{min}}=0.
\end{align}
We now add the non-minimal sector. The action takes the form
\begin{align}\label{SnmII}
    S_{\mbox{non-min}}=\int Q(s_L^\a\Nb\lh_{L\a}+s_R^{\ab}\N\lh_{R\ab}),
\end{align}
where $Q=Q^{\mbox{min}}+Q^{\mbox{non-min}}$. Note that choosing the action to be like
\begin{align}
    \int Q_L(s_L^\a\Nb\lh_{L\a})+Q_R(s_R^{\ab}\N\lh_{R\ab}),
\end{align}
is not adequate since both $Q_L$ and $Q_R$ do not annihilate this expression. The stress-energy tensor from \eqref{SnmII} is
\begin{align}
    T_L^{\mbox{non-min}}=-Q(s_L^\a\N\lh_{L\a}),\quad T_R^{\mbox{non-min}}=-Q(s_R^{\ab}\Nb\l_{R\ab}).
\end{align}
Therefore, the full stress-energy tensors $T_L=T_L^{\mbox{min}}+T_L^{\mbox{non-min}}$ and $T_R=T_R^{\mbox{min}}+T_R^{\mbox{non-min}}$ satisfy $QT_L=QT_R=0$. Our main goal is to find $b_L$ and $b_R$ ghosts such that 
\begin{align}
    Qb_L=T_L,\quad Qb_R=T_R .
\end{align}

We focus in $b_L$. In \cite{Chandia:2019klv} it was shown that there exists a $b_L^0$ satisfying the equation
\begin{align}\label{Qb0}
    &Q_Lb_L^0=T_L^{\mbox{min}}-Q_L(s_L^\a\N\lh_{L\a})=T_L+Q_R(s_L^\a\N\lh_{L\a}).
\end{align}
The construction of $b_L^0$ requires the definition of the field $D_L$ as
\begin{align}
    D_{L\a}=d_{L\a}-(X_L)_\a{}^\b\o_{L\b},
\end{align}
where $X_L$ is given in \eqref{XL}. Note that $x_L=3$ respects the pure spinor gauge invariance $\d\o_{L\a}=(\l_L\g_a)_\a\L^a$. As in the heterotic case of section \ref{sec3}, the RNS-like vector is defined as
\begin{align}\label{GatLis}
    \Gat_L^a=\frac1{2(\l_L\lh_L)}(D_L\g^a\lh_L)+\frac1{8(\l_L\lh_L)^2}(r_L\g^{abc}\lh_L)N_{Lbc},
\end{align}
where $N_{Lab}=\frac12(\l_L\g_{ab}\o_L)$ and transforms under $Q_L$ as
\begin{align}
    Q_L\Gat_L^a=-\frac1{2(\l_L\lh_L)}\Pi^b(\lh_L\g^a\g_b\l_L)-\frac1{4(\l_L\lh_L)^2}(\l_L\g_{bc}r_L)(\lh_L\g^c\g^a\l_L)\Gat_L^b+\Gat_L^b(\St_L)_b{}^a.
\end{align}
The $b_L^0$ field satisfying $Q_L b_L^0=T_L$ is given by 
\begin{align}
    b_L^0=-s_L^\a\N\lh_{L\a}-\o_{L\a}\Pi^\a+\frac1{2(\l_L\lh_L)}(\o_L\g_a\lh_L)(\l_L\g^a\Pi)+\Pi_a\Gat_L^a-\frac1{4(\l_L\lh_L)}(\l_L\g^{ab}r_L)\Gat_{La}\Gat_{Lb}.
\end{align}
Unfortunately, this field does not satisfy $Q_R b_L^0=0$ so $b_L^0$ is not $b_L$. We now complete the construction of the $b_L$-ghost.

The $b_L$-ghost has the generic form
\begin{align}\label{xbL}
    b_L=b_L^0+b_L^1+\cdots+b_L^n+\cdots,
\end{align}
where $b_L^0$ is already known. Note that $b_L^n$ have ghost number $(g_L,g_R)=(-1-n,n)$. We define ghost numbers $(1,0)$ for $\l_L$ and $\oh_L$, and ghost numbers $(-1,0)$ for $\o_L$ and $\lh_L$. Similarly, we assign ghost numbers $(0,1)$ for $\l_R$ and $\oh_R$, and ghost numbers $(0,-1)$ for $\o_R$ and $\lh_R$. All other world-sheet fields have ghost numbers $(0,0)$. Note also that $Q_L$ maps a ghost numbers $(n_L,n_R)$ object to a ghost numbers $(n_L+1,n_R)$ object, and $Q_R$ maps a ghost numbers $(n_L,n_R)$ object to a ghost numbers $(n_L,n_R+1)$ object.

The first line in \eqref{Qb0} implies
\begin{align}
    Qb_L^0=T_L+Q_R(b_L^0+s_L^\a\N\lh_{L\a}).
\end{align}
Using this and applying $Q$ to \eqref{xbL} we obtain
\begin{align}\label{theEQ}
    0=\left(Q_R(b_L^0+s_L^\a\N\lh_{L\a})+Q_Lb_L^1\right)+\left(Q_Rb_L^1+Q_Lb_L^2\right)+\cdots+\left(Q_Rb_L^n+Q_Lb_L^{n+1}\right)+\cdots.
\end{align}
Note that every parentheses match the ghost numbers and, consequently, should vanish. The first term in \eqref{theEQ} gives the equation
\begin{align}
    Q_Lb_L^1+Q_R(b_L^0+s_L^\a\N\lh_{L\a})=0,
\end{align}
or
\begin{align}
    &Q_Lb_L^1+Q_RB_L=0.
\end{align}
where
\begin{align}
    B_L=-\o_{L\a}\Pi^\a+\frac1{2(\l_L\lh_L)}(\o_L\g_a\lh_L)(\l_L\g^a\Pi)+\Pi_a\Gat_L^a-\frac1{4(\l_L\lh_L)}(\l_L\g_{ab}r_L)\Gat_L^a\Gat_L^b .
\end{align}
We now compute $Q_RB_L$, we obtain
\begin{align}\label{QRBL}
    &Q_R B_L=Q_L\left((\o_L P\g_a\l_R)\Gat_L^a-\frac1{2(\l_L\lh_L)}(\o_L\g^b\lh_L)(\l_L\g_bP\g_a\l_R)\Gat_L^a\right)\cr 
    &+Q_L\left(\frac1{2(\l_L\lh_L)}(\o_L\g^b\lh_L)(\l_L\g_bP\g_a\l_R)\Gat_L^a\right)\cr 
    &-(\o_L P\g_a\l_R)Q_L^0\Gat_L^a+\Pi_a Q_R^0\Gat_L^a-\o_{L\a}Q_R^0\Pi^\a+\frac1{2(\l_L\lh_L)}(\o_L\g_a\lh_L)(\l_L\g^a)_\a Q_R^0\Pi^\a\cr 
    &-\frac1{4(\l_L\lh_L)}(\l_L\g_{ab})^\a Q_R^0 r_{L\a}\Gat_L^a\Gat_L^b-\frac1{2(\l_L\lh_L)}(\l_L\g_{ab}r_L)\Gat_L^a Q_R^0\Gat_L^b, 
\end{align}
where the $Q_R^0$ is the corresponding BRST transformation without the rotational contribution. For example,
\begin{align}\label{QR0Gat}
    Q_R^0\Gat_L^a&=\frac1{2(\l_L\lh_L)}(\l_L\g^b\g^a\lh_L)(\o_LP\g_b\l_R)-\frac1{4(\l_L\lh_L)}(\l_L\g_bP\g_c\l_R)(\o_L\g^b\g^c\g^a\lh_L)\cr 
    &-\frac1{8(\l_L\lh_L)^2}(\lh_L\g^{abc}A'_{LR}\lh_L)N_{Lbc}.
\end{align}

Consider the second line of \eqref{QRBL}. It is equal to
\begin{align}\label{Qchi}
    &Q_L\left(\frac1{2(\l_L\lh_L)}(\o_L\g^b\lh_L)(\l_L\g_bP\g_a\l_R)\Gat_L^a\right)\cr
    &=\frac1{2(\l_L\lh_L)^2}(\l_L r_L)(\o_L\g^b\lh_L)(\l_L\g_b P\g_a\l_R)\Gat_L^a\cr 
    &+\frac1{2(\l_L\lh_L)}\left((D_L\g^b\lh_L)-(\o_L\g^b r_L)\right)(\l_L\g_b P\g_a\l_R)\Gat_L^a\cr
    &+\frac1{2(\l_L\lh_L)}(\o_L\g^b\lh_L)(\l_L\g_b)_\a(\g_a\l_R)_{\bb}\l_L^\g\N_\g P^{\a\bb}\cr 
    &-\frac1{4(\l_L\lh_L)^2}(\o_L\g^b\lh_L)(\l_L\g_b P\g_a\l_R)(\lh_L\g^a\g_c\l_L)\Pi^c\cr 
    &-\frac1{8(\l_L\lh_L)^3}(\o_L\g^b\lh_L)(\l_L\g_b P\g_a\l_R)(\l_L\g_{cd}r_L)(\lh_L\g^d\g^a\l_L)\Gat_L^c
\end{align}
Note that the term with $\N_\g P^{\a\bb}$ vanishes. To prove this we recall that one of the constraints of the backgound superfield states that $\N_\g P^{\a\bb}$ is proportional to $C_\g{}^{\a\bb}$ and this field has the form \cite{Bedoya:2006ic} 
\begin{align}
    C_\g{}^{\a\bb}=\d_\g^\a C^{\bb}+\frac14(\g_{cd})_\g{}^\a C^{cd\bb}.
\end{align}
So the term with $\N_\g P^{\a\bb}$ includes the factor
\begin{align}
    (\l_L\g_b)_\a\l_L^\g\left(\d_\g^\a C^{\bb}+\frac14(\g_{cd})_\g{}^\a C^{cd\bb}\right)=(\l_L\g_b\l_L)C^{\bb}+\frac14(\l_L\g_{cd}\g_b\l_L)C^{cd\bb},
\end{align}
which vanishes because of the pure spinor constraint.

We now prove that only the first line in \eqref{QRBL} is not zero. We first note that the terms involving $\Pi^a$ in \eqref{QRBL} vanish. These terms are
\begin{align}
    &-(\o_LP\g_a\l_R)+\frac1{2(\l_L\lh_L)}(\o_L P\g_b\l_R)\left((\lh_L\g^b\g_a\l_L)+(\l_L\g^b\g_a\lh_L)\right)\cr
    &-\frac1{8(\l_L\lh_L)^2}(\lh_L\g_{abc}A'_{LR}\lh_L)N_L{}^{bc}\cr
    &-\frac1{4(\l_L\lh_L)}(\o_L\g_b\g_c\g_a\lh_L)(\l_L\g^bP\g^c\l_R)+\frac1{2(\l_L\lh_L)}(\o_L\g^b\lh_L)(\l_L\g_bP\g_a\l_R)\cr
    &-\frac1{4(\l_L\lh_L)^2}(\o_L\g^b\lh_L)(\lh_L\g^c\g_a\l_L)(\l_L\g_bP\g_c\l_R)
\end{align}
The first line here is zero because the gamma matrices algebra. In the last term, we use $(\lh_L\g^c\g_a\l_L)=2(\l_L\lh_L)-(\lh_L\g_a\g^c\l_L)$ and we obtain that the above expression is equal to
\begin{align}
    &-\frac1{8(\l_L\lh_L)^2}(\lh_L\g_{abc}A'_{LR}\lh_L)N_L{}^{bc}\cr
    &-\frac1{4(\l_L\lh_L)}(\o_L\g_b\g_c\g_a\lh_L)(\l_L\g^bP\g^c\l_R)+\frac1{4(\l_L\lh_L)^2}(\o_L\g^b\lh_L)(\lh_L\g_a\g^c\l_L)(\l_L\g_bP\g_c\l_R).
\end{align}
Note that the second line is invariant under the pure spinor gauge symmetry $\d\o_\a=\L^a(\l_L\g_a)_\a$ and then expanded in terms of $(\l_L\o_L)$ and $N_L{}^{ab}$. Then, we obtain
\begin{align}
    &-\frac1{8(\l_L\lh_L)^2}(\lh_L\g_{abc}A'_{LR}\lh_L)N_L{}^{bc}-\frac1{32(\l_L\lh_L)^2}(\lh_L\g_{abcde}\lh_L)(\l_L\g^{[b}P\g^{c]}\l_R)N_L^{de},
\end{align}
which vanishes after using $A'_{LR}$ of \eqref{A'LR} and using that $\lh_L$ is a pure spinor. Consider the terms in \eqref{QRBL} with two factors of $\Gat_L$. Using the property $(\lh_L\g_a)^\a\Gat_L^a=0$, these terms are equal to
\begin{align}\label{Gat2}
    -\frac12\Gat_L^a\Gat_L^b(\l_L\g_{[a}P\g_{b]}\l_R).
\end{align}
The terms with one factor of $\Gat_L$ in \eqref{QRBL} are equal to
\begin{align}\label{eq1}
    &\frac1{2(\l_L\lh_L)}(D_L\g^b\lh_L)(\l_L\g_b P\g_a\l_R)\Gat_L^a+\frac1{16(\l_L\lh_L)^3}(\l_L\g_{ab}r_L)(\lh_L\g^{bcd}A'_{LR}\lh_L)N_{Lcd}\Gat_L^a\cr
    &-\frac1{8(\l_L\lh_L)^3}(\o_L\g^b\lh_L)(\l_L\g_b P\g_c\l_R)(\l_L\g_{ad}r_L)(\lh_L\g^d\g^c\l_L)\Gat_L^a\cr
    &+\frac1{8(\l_L\lh_L)^2}(\l_L\g_{ab}r_L)(\o_L\g^c\g^d\g^b\lh_L)(\l_L\g_c P\g_d\l_R)\Gat_L^a\cr 
    &+\frac1{2(\l_L\lh_L)^2}(\l_L r_L)(\o_L\g^b\lh_L)(\l_L\g_b P\g_a\l_R)\Gat_L^a-\frac1{2(\l_L\lh_L)}(\o_L\g^b r_L)(\l_L\g_b P\g_a\l_R)\Gat_L^a.
\end{align}
Using the definition of $\Gat_L$ \eqref{GatLis}, the first term here is equal to
\begin{align}\label{eq2}
    \frac12\Gat_L^a\Gat_L^b(\l_L\g_{[a}P\g_{b]}\l_R)-\frac1{8(\l_L\lh_L)^2}(r_L\g_{bcd}\lh_L)N_L{}^{bc}(\l_L\g^d P\g_a\l_R)\Gat_L^a.
\end{align}
Note that the first term cancels \eqref{Gat2}. Consider now the second term in \eqref{eq1}. Using $(\l_L\g_a)_\a(\l_L\g^a)_\a=(\lh_L\g_a)_\a\Gat_L^a=0$ and \eqref{A'LR}, this term is equal to
\begin{align}\label{eq3}
    \frac1{8(\l_L\lh_L)^2}(r_L\g_{bcd}\lh_L)\left(2N_{La}{}^b(\l_R\g^c P\g^d\l_R)-N_L{}^{bc}(\l_R\g^d P\g_a\l_R)+N_L{}^{bc}(\l_R\g_a P\g^d\l_R)\right)\Gat_L^a.
\end{align}
Consider now the term in the second line of \eqref{eq1}. Using again $(\l_L\g_a)_\a(\l_L\g^a)_\a=(\lh_L\g_a)_\a\Gat_L^a=0$ this term becomes
\begin{align}\label{eq4}
    \frac1{4(\l_L\lh_L)^2}(\o_L\g^b\lh_L)(\l_L\g_b P\g_c\l_R)(\l_L\g^c\g_a r_L) \Gat_L^a. 
\end{align}
Then, the equation \eqref{eq1} is equal to
\begin{align}\label{eq5}
    &\frac1{(\l_L\lh_L)^2}(r_L\g_{bcd}\lh_L)\left(\frac14N_{La}{}^b(\l_L\g^c P\g^d\l_R)-\frac14N_L{}^{bc}(\l_L\g^d P\g_a\l_R)+\frac18 N_L{}^{bc}(\l_L\g_a P\g^d\l_R)\right)\Gat_L^a \cr 
    &+\frac1{(\l_L\lh_L)^2}\left(\frac12(\l_L r_L)(\o_L\g_b\lh_L)\eta_{ac}-\frac12(\l_L\lh_L)(\o_L\g_b r_L)\eta_{ac} \right)(\l_L\g^b P\g^c\l_R)\Gat_L^a\cr 
    &+\frac1{(\l_L\lh_L)^2}\left(\frac14(\o_L\g_b\lh_L)(\l_L\g_c\g_a r_L)+\frac18(\l_L\g_{ad}r_L)(\o_L\g_b\g_c\g^d\lh_L)\right)(\l_L\g^b P\g^c\l_R)\Gat_L^a.
\end{align}
It turns out that the last two lines can be expressed as
\begin{align}\label{eq6}
    &\frac1{(\l_L\lh_L)^2}\l_L^\a\o_{L\b}\left(\frac12 r_{L\a}(\g_b\lh_L)^\b\eta_{ac}-\frac12\lh_{L\a}(\g_b r_L)^\b\eta_{ac}\right.\cr
    &+\left.\frac14(\g_b\lh_L)^\b(\g_c\g_a r_L)_\a+\frac18(\g_{ad}r_L)_\a(\g_b\g_c\g^d\lh_L)^\b \right)(\l_L\g^b P\g^c\l_R)\Gat_L^a.
\end{align}
Expanding 
\begin{align}\label{lois}
    \l_L^\a\o_{L\b}=\frac1{16}(\l_L\o_L)\d_\b^\a-\frac1{16}N_L{}^{ab}(\g_{ab})_\b{}^\a+\frac1{24\times16}(\l_L\g^{abcd}\o_L)(\g_{abcd})_\b{}^\a,
\end{align}
and using $(\lh_L\g_a)_\a\Gat_L^a=0$ together with the identities $\g^d\g_{abc}\g_d=-4\g_{abc}, \g^f\g_{abcde}\g_f=0, \g^h\g_{abcdefg}\g_h=4\g_{abcdefg}$, we obtain that \eqref{eq6} exactly cancels the first line in \eqref{eq5}. Then, we have proved that
\begin{align}
    Q_Lb_L^1+Q_R B_L=0,
\end{align}
where 
\begin{align}\label{bL1is}
    b_L^1=-(\o_L P\g_a\l_R)\Gat_L^a+\frac1{2(\l_L\lh_L)}(\o_L\g^b\lh_L)(\l_L\g_bP\g_a\l_R)\Gat_L^a .
\end{align}
Continuing the construction shown in \eqref{theEQ}, we need $Q_R b_L^1$. The rotational parts in $Q_R b_L^1$ add to zero, so we have
\begin{align}\label{QRbL1}
    Q_R b_L^1=-(\o_L P\g_a\l_R)Q_R^0\Gat_L^a+\frac1{2(\l_L\lh_L)}(\o_L\g^b\lh_L)(\l_L\g_bP\g_a\l_R)Q_R^0\Gat_L^a.
\end{align}
The result of $Q_R^0\Gat_L^a$ is given in \eqref{QR0Gat}. We rewrite this result as follows 
\begin{align}
    &Q_R^0\Gat_L^a=-\frac1{2(\l_L\lh_L)}(\l_L\g^{ab}\lh_L)(\o_L P\g_b\l_R)+\frac1{4(\l_L\lh_L)}(\o_L\g^b\g^{ac}\lh_L)(\l_L\g_b P\g_c\l_R)\cr
    &+\frac1{16(\l_L\lh_L)^2}(\lh_L\g^{abcde}\lh_L)N_{Lbc}(\l_L\g_d P\g_e\l_R)\cr
    &+\frac12(\o_L P\g^a\l_R)-\frac1{4(\l_L\lh_L)}(\o_L\g^b\lh_L)(\l_L\g_b P\g^a\l_R).
\end{align}
Note that the terms of the last line do not contribute to \eqref{QRbL1} because $(\g_a\l_R)_{\ab}(\g^a\l_R)_{\bb}=0$. So, equation \eqref{QRbL1} becomes
\begin{align}\label{bigEQ}
    &Q_Rb_L^1=-(\o_LP\g_a\l_R)\left(-\frac1{2(\l_L\lh_L)}(\l_L\g^{ab}\lh_L)(\o_LP\g_b\l_R)+\frac1{4(\l_L\lh_L)}
(\o_L\g^b\g^{ac}\lh_L)(\l_L\g_bP\g_c\l_R)\right.\cr
&+\left.\frac1{16(\l_L\lh_L)^2}(\lh_L\g^{abcde}\lh_L)N_{Lbc}(\l_L\g_dP\g_e\l_R)\right)\cr 
&+\frac1{2(\l_L\lh_L)}(\o_L\g^f\lh_L)(\l_L\g_fP\g_a\l_R)\left(-\frac1{2(\l_L\lh_L)}(\l_L\g^{ab}\lh_L)(\o_LP\g_b\l_R)\right.\cr
&+\left.\frac1{4(\l_L\lh_L)}(\o_L\g^b\g^{ac}\lh_L)(\l_L\g_bP\g_c\l_R)+\frac1{16(\l_L\lh_L)^2}(\lh_L\g^{abcde}\lh_L)N_{Lbc}(\l_L\g_dP\g_e\l_R)\right).
\end{align}
The first term is automatically zero. Consider the second and the fourth terms. They can be written as
\begin{align}
    &-\frac1{4(\l_L\lh_L)^2}(\o_LP\g_a\l_R)\left((\l_L\lh_L)(\o_L\g^b\g^{ac}\lh_L)+(\o_L\g^b\lh_L)(\l_L\g^{ca}\lh_L)\right)(\l_L\g_bP\g_c\l_R)\cr 
    &=-\frac1{4(\l_L\lh_L)^2}(\o_LP\g_a\l_R)\l_L^\a\o_{L\b}\left(\lh_{L\a}(\g^b\g^{ac}\lh_L)^\b+(\g^b\lh_L)^\b(\g^{ca}\lh_L)_\a\right)(\l_L\g_bP\g_c\l_R).
\end{align}
Using the expansion \eqref{lois} together with the conditions $\lh_L\g^a\lh_L=\l_L\g^a\l_L=0$ this expression is equal to 
\begin{align}
    \frac1{16(\l_L\lh_L)^2}(\o_LP\g_a\l_R)(\lh_L\g^{abcde}\lh_L)N_{Lbc}(\l_L\g_dP\g_e\l_R),
\end{align}
which cancels the third term in \eqref{bigEQ}. Consider now the fifth term in \eqref{bigEQ}. It contains the factor
\begin{align}\label{eqpp}
    &\frac1{4(\l_L\lh_L)^2}(\l_L\lh_L)(\o_L\g^b\g^{ac}\lh_L)(\l_L\g_bP\g_c\l_R)\cr 
    &=\frac1{4(\l_L\lh_L)^2}\l_L^\a\o_{L\b} \lh_{L\a}(\g^b\g^{ac}\lh_L)^\b (\l_L\g_bP\g_c\l_R).
\end{align}
Using the expansion \eqref{lois} and the pure spinor conditions we obtain that \eqref{eqpp} is equal to
\begin{align}\label{almost}
    -\frac1{32(\l_L\lh_L)^2}(\lh_L\g^{abcde}\lh_L)N_{Lbc} (\l_L\g_dP\g_e\l_R)+\frac1{4(\l_L\lh_L)^2}A,
\end{align}
where
\begin{align}\label{AIS}
    A&=-\frac{1}{24\times16}(\l_L\g_{defg}\o_L)(\lh_L\g^{adefg}\lh_L)(\l_L\g_bP\g_c\l_R)\eta^{bc}\cr
    &-\frac{1}{16\times6}(\l_L\g_{defg}\o_L)(\lh_L\g^{abdef}\lh_L)(\l_L\g_bP\g^g\l_R)\cr
    &+\frac{1}{24\times16}(\l_L\g_{defg}\o_L)(\lh_L\g^{cdefg}\lh_L)(\l_L\g^aP\g_c\l_R)\cr
    &-\frac{1}{16\times6}(\l_L\g_{defg}\o_L)(\lh_L\g^{bcdef}\lh_L)(\l_L\g_bP\g_c\l_R)\eta^{ga}.
\end{align}
 Using the identities
\begin{align}
    &(\g^{abcd})_\a{}^\b(\g_{abcd})_\g{}^\r=48\g^a_{\a\g}\g_a^{\b\r}-48\d_\a^\b\d_\g^\r+288\d_\a^\r\d_g^\b,\cr
    &(\g^{abc})^{\a\b}(\g_{abc})^{\g\r}=-20\g_a^{\a\b}(\g^a)^{\g\r}-32\g_a^{\a\g}(\g^a)^{\b\r}-8\g_a^{\a\r}(\g^a)^{\b\g},
\end{align}
and pure spinor conditions the expression \eqref{AIS} is reduced to
\begin{align}
    A=-\frac18(\lh_L\g^{abcde}\lh_L)N_{Lbc}(\l_L\g_dP\g_e\l_R).
\end{align}
Using this we note that \eqref{almost} is equal to
\begin{align}
    -\frac1{16(\l_L\lh_L)^2}(\lh_L\g^{abcde}\lh_L)N_{Lbc} (\l_L\g_dP\g_e\l_R),
\end{align}
which cancels the last term in \eqref{bigEQ}. Therefore, we have proved that
\begin{align}
    Q_Rb_L^1=0.
\end{align}
Therefore, the construction of \eqref{theEQ} stops and we have the $b_L$-ghost equal to
\begin{align}
    b_L=b_L^0+b_L^1,
\end{align}
where
\begin{align}
    &b_L^0=-s_L^\a\N\lh_{L\a}-\o_{L\a}\Pi^\a+\frac1{2(\l_L\lh_L)}(\o_L\g_a\lh_L)(\l_L\g^a\Pi)+\Pi_a\Gat_L^a-\frac1{4(\l_L\lh_L)}(\l_L\g^{ab}r_L)\Gat_{La}\Gat_{Lb},\cr
    &b_L^1=-(\o_L P\g_a\l_R)\Gat_L^a+\frac1{2(\l_L\lh_L)}(\o_L\g^b\lh_L)(\l_L\g_bP\g_a\l_R)\Gat_L^a,
\end{align}
with
\begin{align}
    \Gat_L^a=\frac1{2(\l_L\lh_L)}(D_L\g^a\lh_L)+\frac1{8(\l_L\lh_L)^2}(r_L\g^{abc}\lh_L)N_{Lbc}.
\end{align}

For the R-sector the construction of $b_R$ is similar. We just quote the result. The $b_R$-ghost is given by
\begin{align}
    b_R=b_R^0+b_R^1,
\end{align}
where
\begin{align}
    &b_R^0=-s_R^{\ab}\Nb\lh_{R\ab}-\o_{R\ab}\Pib^{\ab}+\frac1{2(\l_R\lh_R)}(\o_R\g_a\lh_R)(\l_R\g^a\Pib)+\Pib_a\Gat_R^a-\frac1{4(\l_R\lh_R)}(\l_R\g^{ab}r_R)\Gat_{Ra}\Gat_{Rb},\cr
    &b_R^1=(\l_L P\g_a\o_R)\Gat_R^a-\frac1{2(\l_R\lh_R)}(\o_R\g^b\lh_R)(\l_L\g_aP\g_b\l_R)\Gat_R^a,
\end{align}
with
\begin{align}
    \Gat_R^a=\frac1{2(\l_R\lh_R)}(D_R\g^a\lh_R)+\frac1{8(\l_R\lh_R)^2}(r_R\g^{abc}\lh_R)N_{Rbc},
\end{align}
where $N_{Rbc}=\frac12(\l_R\g_{ab}\o_R)$ and $D_{R\ab}=d_{R\ab}-X_{R\ab}{}^{\bb}\o_{R\bb}$ with $X_R$ given in \eqref{XR} with the value $x_R=3$.

In conclusion we have constructed $b_L$ and $b_R$ ghosts in the pure spinor formalism in a generic type II supergravity background.

{\small
\bibliographystyle{abe}
\bibliography{mybib}{}
}

\end{document}